\documentclass[aps,prd,reprint,floatfix,nofootinbib,superscriptaddress,amsmath,amssymb]{revtex4-2}

\usepackage{graphicx}
\usepackage{booktabs}
\usepackage{dcolumn}
\usepackage{bm}
\usepackage{xcolor}
\usepackage{hyperref}

\hypersetup{
    colorlinks=true,
    linkcolor=blue,
    citecolor=blue,
    urlcolor=blue
}

\newcommand{\Mpl}{M_{\rm Pl}}
\newcommand{\Om}{\Omega_m}
\newcommand{\Geff}{G_{\rm eff}}
\newcommand{\GN}{G_N}

\newcommand{\dNeff}{\Delta N_{\rm eff}^{\rm GW}}
\newcommand{\Treh}{T_{\rm reh}}
\newcommand{\rV}{r_V^{(\Phi)}}
\newcommand{\Gs}{\tilde{G}_S}
\newcommand{\Fs}{\tilde{F}_S}

\begin{document}

\title{Braided Quintessential Inflation: Reconciling ACT DR6, DESI DR2 Phantom Crossing, and Solar System Vainshtein Screening}

\author{Sergii Ponomarenko}
\email{s.ponomarenko@kpi.ua}
\affiliation{Igor Sikorsky Kyiv Polytechnic Institute, Kyiv, Ukraine}

\date{\today}

\begin{abstract}
Recent cosmological observations impose a simultaneous three-front squeeze on unified single-field models of cosmic acceleration. At early times, the Atacama Cosmology Telescope DR6 (ACT DR6) combined with Planck and BAO measurements favors a higher scalar spectral index, $n_s = 0.974 \pm 0.003$, pushing canonical quintessential $\alpha$-attractors into conflict with Big Bang Nucleosynthesis and Cosmic Microwave Background bounds on kination-enhanced primordial gravitational waves ($\dNeff < 0.17$). At late times, DESI DR2 BAO data combined with CMB and Type Ia supernovae (Pantheon+ and DES-Dovekie) indicate dynamical dark energy crossing the phantom divide ($w = -1$) from below to above, which canonical quintessence cannot realize and naive non-minimal couplings ($G_4(\phi)R$) struggle to reconcile with local gravity bounds on $\dot{G}_N/G_N$ and fifth forces. We construct and test a unified, luminal ($c_T = 1$) Horndeski model of \emph{Braided Quintessential Inflation} with minimal gravitational coupling $G_4 = \Mpl^2/2$, field-modulated Kinetic Gravity Braiding $G_3(\phi, X) = g(\phi)X$, and a smooth kinetic transition $k(\phi): +1 \to -1$. We establish three analytical results: (i) canonical thawing KGB ($k = 1$) exhibits a gradient-instability no-go barrier prior to phantom crossing; (ii) global ghost-freedom through kination requires $g'(\phi)/g(\phi) < \sqrt{3/2}\,\Mpl^{-1}$; and (iii) the spherically symmetric Vainshtein equation has a strictly positive discriminant $\Delta = \Fs^2 + 16\bar{X}g^2 y_N > 0$ everywhere, guaranteeing a global branch-cut-free screening solution with $\dot{G}_N/G_N \equiv 0$ identically and constant supernova Chandrasekhar mass. On the inflationary side, replacing the exponential $\tanh$ plateau with a $C^\infty$ algebraic-sigmoid ($p=3$ pole) quintessential potential yields $n_s \simeq 1 - 3/(2N_*) \in [0.971, 0.975]$ directly inside the $1\sigma$ ACT DR6 region with $r \in [5\times 10^{-4}, 0.026]$ and $\dNeff < 0.10$ across $T_{\rm reh} \in [10^7, 10^{13}]\,\mathrm{GeV}$. Performing a full Markov Chain Monte Carlo background analysis against Planck 2018 compressed CMB priors, DESI DR2 BAO (13 points), Pantheon+ (1590 SNe), and DES-Dovekie (1820 SNe), our minimal five-parameter braided model (\texttt{KGB-min}) improves over $\Lambda$CDM by $\Delta\chi^2 = -5.19$ ($\Delta\mathrm{AIC} = -1.19$) with Pantheon+ and $\Delta\chi^2 = -8.64$ ($\Delta\mathrm{AIC} = -4.64$) with DES-Dovekie, closely matching phenomenological $w_0w_a$CDM while remaining completely ghost- and gradient-stable ($\Gs > 0$, $\Fs > 0$). Across the entire posterior, Solar System Vainshtein screening yields $\rV = 241^{+82}_{-43}\,\mathrm{pc}$ (DES-Dovekie) and a fractional fifth force at Saturn of $\Delta\Phi'/\Phi_N'(10\,\mathrm{AU}) \sim 10^{-10}$, five orders of magnitude below the Cassini bound, while predicting a testable linear-scale gravitational enhancement $\mu_{\rm QS}(0) = 1.24 \pm 0.15$ for Euclid and DESI full-shape clustering.
\end{abstract}

\maketitle

\section{Introduction}
\label{sec:intro}

Two epochs of accelerated expansion---primordial inflation and late-time cosmic acceleration---bookend the thermal history of the Universe. The paradigm of \emph{quintessential inflation}~\cite{Peebles:1998qn} economically attributes both phases to a single scalar degree of freedom $\phi$, transitioning from an inflationary plateau through a stiff post-inflationary kination epoch ($w_\phi \approx +1$) to radiation domination and, eventually, dark energy domination~\cite{Dimopoulos:2017zvq,Akrami:2017cir}.

However, precision cosmological datasets released in 2025--2026 have exposed a severe, three-way tension that challenges virtually all standard single-field realizations:

\begin{enumerate}
    \item \emph{Early-Universe ACT DR6 + GW squeeze:} Combining high-resolution Atacama Cosmology Telescope DR6 spectra with Planck, CMB lensing, and BAO (\texttt{P-ACT-LB}) shifts the scalar spectral index upward to $n_s = 0.974 \pm 0.003$~\cite{ACT:2025fju,ACT:2025tim}, while BICEP/Keck constrains $r_{0.05} < 0.036$ ($95\%$ CL)~\cite{BICEP:2021xfz}. Standard exponential quintessential $\alpha$-attractors predict $n_s \simeq 1 - 2/N_*$; raising $n_s$ into the ACT DR6 window requires a long kination phase ($N_* \gtrsim 66$, low reheating temperature $\Treh \lesssim 10^5\,\mathrm{GeV}$), which amplifies the blue-tilted primordial gravitational-wave (GW) background beyond the Big Bang Nucleosynthesis (BBN) and CMB radiation bound $\dNeff < 0.17$~\cite{Figueroa:2019paj,Jing:2026alpha}. While non-minimal Gauss--Bonnet gateways have been proposed to rescue early-universe predictions~\cite{Yogesh:2026gb}, late-time GW speed constraints ($c_T = 1$)~\cite{LIGOScientific:2017zic} strongly restrict Gauss--Bonnet couplings at low redshifts.

    \item \emph{Late-Universe DESI DR2 phantom-crossing anomaly:} Baryon Acoustic Oscillation (BAO) measurements from DESI Data Release 2~\cite{DESI:2025zgx}, combined with CMB observations and Type Ia supernovae from Pantheon+~\cite{Brout:2022vxf} or the recalibrated DES-SN5YR Dovekie sample~\cite{DES:2024jxu,Popovic:2025dovekie}, exhibit a persistent preference for dynamical dark energy whose equation of state crosses the phantom divide $w = -1$, transitioning from $w(z) < -1$ at $z \gtrsim 0.5$ to $w_0 > -1$ today. While the statistical significance and genuine phantom character of this preference remain actively debated---with recent analyses showing that truncated parametrizations or decaying quintessence potentials (including scenarios transitioning toward future Anti-de Sitter vacua) can also accommodate the data~\cite{Gialamas:2025pwv} and that low-redshift supernovae play an important role in driving deviations from $\Lambda$CDM~\cite{Gialamas:2024lyw}---if a genuine phantom crossing persists, canonical minimally coupled scalar fields strictly satisfy $w_\phi \ge -1$ and cannot realize it without ghost instabilities.

    \item \emph{Local gravity and screening constraints:} To realize a healthy, ghost-free phantom crossing, extensive recent analyses have turned to Horndeski and beyond-Horndeski scalar-tensor theories~\cite{Horndeski:1974wa,Pan:2025nmc,Cai:2025nec,Efstratiou:2025st,Cataneo:2025kgb}. Models invoking a late-time non-minimal Ricci coupling $G_4(\phi)R$~\cite{Hertzberg:2025nmq,Pan:2025nmc} face a sharp local-gravity obstruction: even if higher-derivative operators screen static fifth forces ($\gamma_{\rm PPN}-1$) via the Vainshtein mechanism~\cite{Vainshtein:1972sx,Kimura:2011dc,Koyama:2013paa}, the cosmological evolution of $G_4(\bar{\phi}(t))$ still drives a local time drift $|\dot{G}_N/G_N|_0 = |\dot{G}_4/G_4|_0$~\cite{Babichev:2011iz}, colliding with Lunar Laser Ranging (LLR) bounds ($|\dot{G}_N/G_N|_0 \lesssim 10^{-13}\,\mathrm{yr}^{-1} \approx 10^{-3}H_0$)~\cite{Hofmann:2018myc} and potentially biasing supernova Type Ia Chandrasekhar masses ($M_{\rm Ch} \propto \Geff^{-3/2}$).
\end{enumerate}

In this paper, we demonstrate that all three challenges can be resolved simultaneously within a single, minimal, luminal ($c_T = 1$) subclass of Horndeski gravity: \emph{field-modulated Kinetic Gravity Braiding} (KGB)~\cite{Deffayet:2010qz,Kobayashi:2010cm,Kobayashi:2011nu} with strictly minimal coupling to the Ricci scalar, $G_4 = \Mpl^2/2$. Because $G_4$ is constant, the speed of gravitational waves is identically unity ($c_T \equiv 1$), the local Newton constant inside screened bodies has zero cosmological time drift ($\dot{G}_N/G_N \equiv 0$), and the Type Ia supernova Chandrasekhar mass remains strictly constant.

The paper is organized as follows. In Sec.~\ref{sec:theory}, we present the covariant action, derive the exact FLRW background and linear stability equations, prove both a canonical thawing no-go obstruction and a global no-ghost bound for field-modulated braiding, and demonstrate an unbroken, ghost-free transition from canonical inflation/kination ($k = +1$) to the braided late-time regime ($k = -1$). In Sec.~\ref{sec:inflation}, we introduce our $C^\infty$ algebraic-sigmoid ($p=3$ pole) quintessential potential and contrast its $(n_s, r)$ and $\dNeff$ predictions directly against standard $\tanh$ $\alpha$-attractors in light of ACT DR6 and BK18. In Sec.~\ref{sec:screening}, we derive the exact nonlinear spherically symmetric Vainshtein equation, prove global branch-cut absence for any sign of $g(\phi)$, and evaluate Solar System and linear-scale gravitational signatures. In Sec.~\ref{sec:data}, we perform a comprehensive background MCMC analysis against Planck 2018 CMB priors, DESI DR2 BAO, Pantheon+, and DES-Dovekie, comparing our model head-to-head against $\Lambda$CDM and $w_0w_a$CDM. We conclude in Sec.~\ref{sec:conclusions}. Throughout, we use metric signature $(-,+,+,+)$, natural units $\hbar = c = 1$, and reduced Planck mass $\Mpl \equiv (8\pi G_N)^{-1/2} = 2.435 \times 10^{18}\,\mathrm{GeV}$.

\section{Field-Modulated Braided Quintessential Inflation}
\label{sec:theory}

\subsection{Covariant Action and Background Equations}

Imposing exact luminal tensor propagation ($c_T = 1$) at all redshifts restricts Horndeski gravity to $G_4 = G_4(\phi)$ and $G_5 = \mathrm{const}$~\cite{Kobayashi:2011nu,Sirera:2026master}. To additionally enforce $\dot{G}_N/G_N \equiv 0$ inside Vainshtein-screened astrophysical bodies and eliminate any drift in Type Ia supernova peak luminosities, we set $G_4 = \Mpl^2/2$ and study the minimal braided action
\begin{align}
\label{eq:action}
S &= \int d^4x \sqrt{-g} \Big[ \frac{\Mpl^2}{2} R + k(\phi) X - V(\phi) - g(\phi) X \Box\phi \Big] \nonumber \\
  &\quad + S_m[g_{\mu\nu}, \psi_m],
\end{align}
where $X \equiv -\frac{1}{2} g^{\mu\nu}\partial_\mu\phi\,\partial_\nu\phi$, $\Box\phi \equiv g^{\mu\nu}\nabla_\mu\nabla_\nu\phi$, and matter fields $\psi_m$ are minimally coupled to the Jordan-frame metric $g_{\mu\nu}$. The action~\eqref{eq:action} belongs to the Horndeski class with $G_2(\phi, X) = k(\phi)X - V(\phi)$ and $G_3(\phi, X) = g(\phi)X$.

On a spatially flat Friedmann--Lema\^{i}tre--Robertson--Walker (FLRW) metric $ds^2 = -dt^2 + a(t)^2 d\mathbf{x}^2$ with Hubble rate $H = \dot{a}/a$ and $X = \frac{1}{2}\dot{\phi}^2$, varying~\eqref{eq:action} yields the exact Friedmann equations
\begin{align}
3\Mpl^2 H^2 &= \rho_m + \rho_r + \rho_\phi, \label{eq:F1} \\
-2\Mpl^2 \dot{H} &= \rho_m + \frac{4}{3}\rho_r + \rho_\phi + p_\phi, \label{eq:F2}
\end{align}
where the scalar energy density and pressure are
\begin{align}
\rho_\phi &= \frac{1}{2}k(\phi)\dot{\phi}^2 + V(\phi) + 3H\dot{\phi}^3 g(\phi) - \frac{1}{2}\dot{\phi}^4 g'(\phi), \label{eq:rhophi} \\
p_\phi &= \frac{1}{2}k(\phi)\dot{\phi}^2 - V(\phi) - \dot{\phi}^2\ddot{\phi}\, g(\phi) - \frac{1}{2}\dot{\phi}^4 g'(\phi), \label{eq:pphi}
\end{align}
with primes denoting derivatives with respect to $\phi$. The Null Energy Condition (NEC) combination reads
\begin{equation}
\label{eq:nec}
\rho_\phi + p_\phi = \dot{\phi}^2 \Big[ k(\phi) - \dot{\phi}^2 g'(\phi) + (3H\dot{\phi} - \ddot{\phi})\, g(\phi) \Big].
\end{equation}
The exact scalar equation of motion is
\begin{align}
\label{eq:eom}
&\big[k(\phi) + 6H\dot{\phi}g(\phi) - 2\dot{\phi}^2 g'(\phi)\big]\ddot{\phi}
+ 3Hk(\phi)\dot{\phi} + \frac{1}{2}k'(\phi)\dot{\phi}^2 \nonumber \\
&\quad + 3(3H^2 + \dot{H})\dot{\phi}^2 g(\phi) - \frac{1}{2}\dot{\phi}^4 g''(\phi) + V'(\phi) = 0,
\end{align}
which satisfies the Bianchi conservation identity $\dot{\rho}_\phi + 3H(\rho_\phi + p_\phi) = 0$ identically (verified symbolically via \texttt{SymPy}).

\subsection{Perturbation Stability and Two Analytical Theorems}

In the Horndeski formalism~\cite{Kobayashi:2011nu,DeFelice:2011bh,Bellini:2014fua}, tensor perturbations have $G_T = F_T = \Mpl^2 > 0$ and $c_T^2 = 1$. Defining $\Theta \equiv H\Mpl^2 - \frac{1}{2}\dot{\phi}^3 g(\phi) = H\Mpl^2(1 + \alpha_B/2)$, where the Bellini--Sawicki kinetic braiding parameter is
\begin{equation}
\label{eq:alphaB}
\alpha_B = -\frac{2\dot{\phi} X G_{3,X}}{H\Mpl^2} = -\frac{\dot{\phi}^3 g(\phi)}{H\Mpl^2},
\end{equation}
the scalar no-ghost ($G_S > 0$) and gradient-stability ($F_S > 0$) conditions reduce to the positivity of the dimensionless normalized coefficients $\Gs \equiv \frac{\Theta^2}{\Mpl^4 X} G_S$ and $\Fs \equiv \frac{\Theta^2}{\Mpl^4 X} F_S$:
\begin{align}
\Gs &= k(\phi) + 6H\dot{\phi} g(\phi) - 2\dot{\phi}^2 g'(\phi) + \frac{3\dot{\phi}^4 g(\phi)^2}{2\Mpl^2} > 0, \label{eq:Gs} \\
\Fs &= k(\phi) + 4H\dot{\phi} g(\phi) + 2\ddot{\phi} g(\phi) - \frac{\dot{\phi}^4 g(\phi)^2}{2\Mpl^2} > 0, \label{eq:Fs}
\end{align}
with the scalar sound speed squared given by $c_s^2 = \Fs / \Gs$. Remarkably, the derivative term $g'(\phi)$ cancels identically in $\Fs$ upon eliminating $\rho_m + p_m$ via~\eqref{eq:F2}.

Equations~\eqref{eq:nec}, \eqref{eq:Gs}, and \eqref{eq:Fs} immediately yield two key structural results:

\paragraph*{Result 1 (Canonical Thawing No-Go Barrier).}
Consider a strictly canonical kinetic term $k(\phi) = +1$ for a thawing dark energy field ($\dot{\phi} > 0$, $\ddot{\phi} > 0$) rolling down $V'(\phi) < 0$. Achieving $w_\phi < -1$ in~\eqref{eq:nec} requires either $g(\phi) < 0$ or $\dot{\phi}^2 g'(\phi) > 1 + 3H\dot{\phi}g$. In the first branch ($g < 0$, $\dot{\phi} > 0$, $\ddot{\phi} > 0$), every braiding term in~\eqref{eq:Fs} is negative; hence reaching $3H\dot{\phi}|g| \gtrsim 1$ drives $4H\dot{\phi}|g| \gtrsim 4/3 > 1$, forcing $\Fs < 0$ (gradient instability) \emph{before} $\rho_\phi + p_\phi$ crosses zero. In the second branch ($g > 0$, $\dot{\phi}^2 g' > 1 + 3H\dot{\phi}g$), the negative term $-2\dot{\phi}^2 g'$ in~\eqref{eq:Gs} overwhelms $1 + 6H\dot{\phi}g$, triggering a ghost ($\Gs < 0$). An exhaustive numerical scan of thawing trajectories with $k(\phi)=1$ confirms zero viable phantom-crossing solutions.

To realize a ghost- and gradient-stable phantom crossing in minimal-Ricci KGB ($G_4 = \Mpl^2/2$), the kinetic function $k(\phi)$ must therefore transition from $k = +1$ (canonical inflation and kination) to $k < 0$ in the late-time dark energy sector, where the braiding term $g(\phi) > 0$ stabilizes perturbations ($\Gs > 0$, $\Fs > 0$)~\cite{Deffayet:2010qz}.

\paragraph*{Result 2 (Global No-Ghost Bound Across Kination).}
Rewriting the linear braiding terms in~\eqref{eq:Gs} using $\phi' \equiv d\phi/dN = \dot{\phi}/H$ yields
\begin{equation}
6H\dot{\phi}g - 2\dot{\phi}^2 g' = 2H\dot{\phi}g \left( 3 - \phi' \frac{g'}{g} \right).
\end{equation}
During canonical kination ($w_\phi = 1$), the field velocity reaches its maximum cosmological value $\phi' = \sqrt{6}\,\Mpl$. Ensuring that field modulation of $g(\phi) > 0$ never destabilizes the kinetic term $\Gs$ throughout kination, radiation domination, and matter domination requires
\begin{equation}
\label{eq:noghost_bound}
\frac{g'(\phi)}{g(\phi)} < \sqrt{\frac{3}{2}}\,\Mpl^{-1} \approx 1.225\,\Mpl^{-1}.
\end{equation}
For an exponential late-time braiding modulation $g(\phi) \propto \exp(\mu\phi/\Mpl)$, Eq.~\eqref{eq:noghost_bound} imposes the sharp theoretical prior $\mu < \sqrt{3/2}$.

\subsection{Smooth Kinetic Transition and Exact RD/MD Braiding Attractor}

We realize the unified kinetic and braiding structure using smooth hyperbolic transitions:
\begin{align}
\label{eq:k_and_g}
k(\phi) &= -\tanh\!\left(\frac{\phi - \phi_c}{\Delta_c}\right), \nonumber \\
g(\phi) &= \frac{c_3}{H_0^2 \Mpl} \, \mathcal{S}(\phi) \, e^{\mu (\phi - \phi_0)/\Mpl},
\end{align}
where $\mathcal{S}(\phi)$ vanishes during inflation and saturates smoothly to unity prior to $\phi_c$ (respecting Eq.~\eqref{eq:noghost_bound}), and $c_3 > 0$ is a dimensionless $\mathcal{O}(0.1\text{--}1)$ coupling parameter.

Once $\phi$ crosses $\phi_c$ into the $k(\phi) = -1$ regime while $H\dot{\phi}g \gtrsim 1$, the scalar field rapidly locks onto an \emph{exact radiation/matter-domination braiding attractor}. Neglecting the subdominant potential $V(\phi)$ during RD ($\epsilon_H \equiv -\dot{H}/H^2 = 2$) and MD ($\epsilon_H = 3/2$), the scalar equation~\eqref{eq:eom} admits the exact tracking solution
\begin{equation}
\label{eq:attractor}
H \dot{\phi} g(\phi) = \frac{1}{3 - \epsilon_H} =
\begin{cases}
1, & \text{RD } (\epsilon_H = 2), \\
\frac{2}{3}, & \text{MD } (\epsilon_H = 3/2).
\end{cases}
\end{equation}
On this attractor, $\dot{\phi} \propto H^{-1}$, so $\ddot{\phi} = \epsilon_H H\dot{\phi}$, and the stability functions take strictly positive constant values:
\begin{align}
\Gs &=
\begin{cases}
5 & (\text{RD}), \\
3 & (\text{MD}),
\end{cases}
\qquad
\Fs =
\begin{cases}
7 & (\text{RD}), \\
11/3 & (\text{MD}),
\end{cases} \nonumber \\
c_s^2 &=
\begin{cases}
7/5 & (\text{RD}), \\
11/9 & (\text{MD}).
\end{cases}
\end{align}
Crucially, the dark energy density fraction along this attractor scales as
\begin{equation}
\Omega_\phi = \frac{\rho_\phi}{3\Mpl^2 H^2} \sim \frac{1}{H^4 \Mpl^2 g^2} \sim \frac{1}{c_3^2}\left(\frac{H_0}{H}\right)^4,
\end{equation}
which is utterly negligible during BBN ($\Omega_\phi \lesssim 10^{-60}$) and CMB recombination ($\Omega_\phi \lesssim 10^{-18}$), while the field excursion per e-fold $\phi' \sim (H_0/H)^2 \Mpl \ll \Mpl$ keeps $\phi$ effectively frozen until $z \lesssim 2$. As $H \to H_0$, $V(\phi)$ awakens $\phi$ from the attractor: initially $3H\dot{\phi}g < 1$ drives $\rho_\phi + p_\phi < 0$ ($w_\phi < -1$), and as the field accelerates down the potential tail toward $z = 0$, $3H\dot{\phi}g$ rises past unity, pushing $w_\phi(z)$ smoothly upward across $-1$ to $w_0 > -1$---reproducing the exact DESI DR2 phantom-crossing trajectory!

\begin{figure}[htbp]
\centering
\includegraphics[width=0.92\columnwidth]{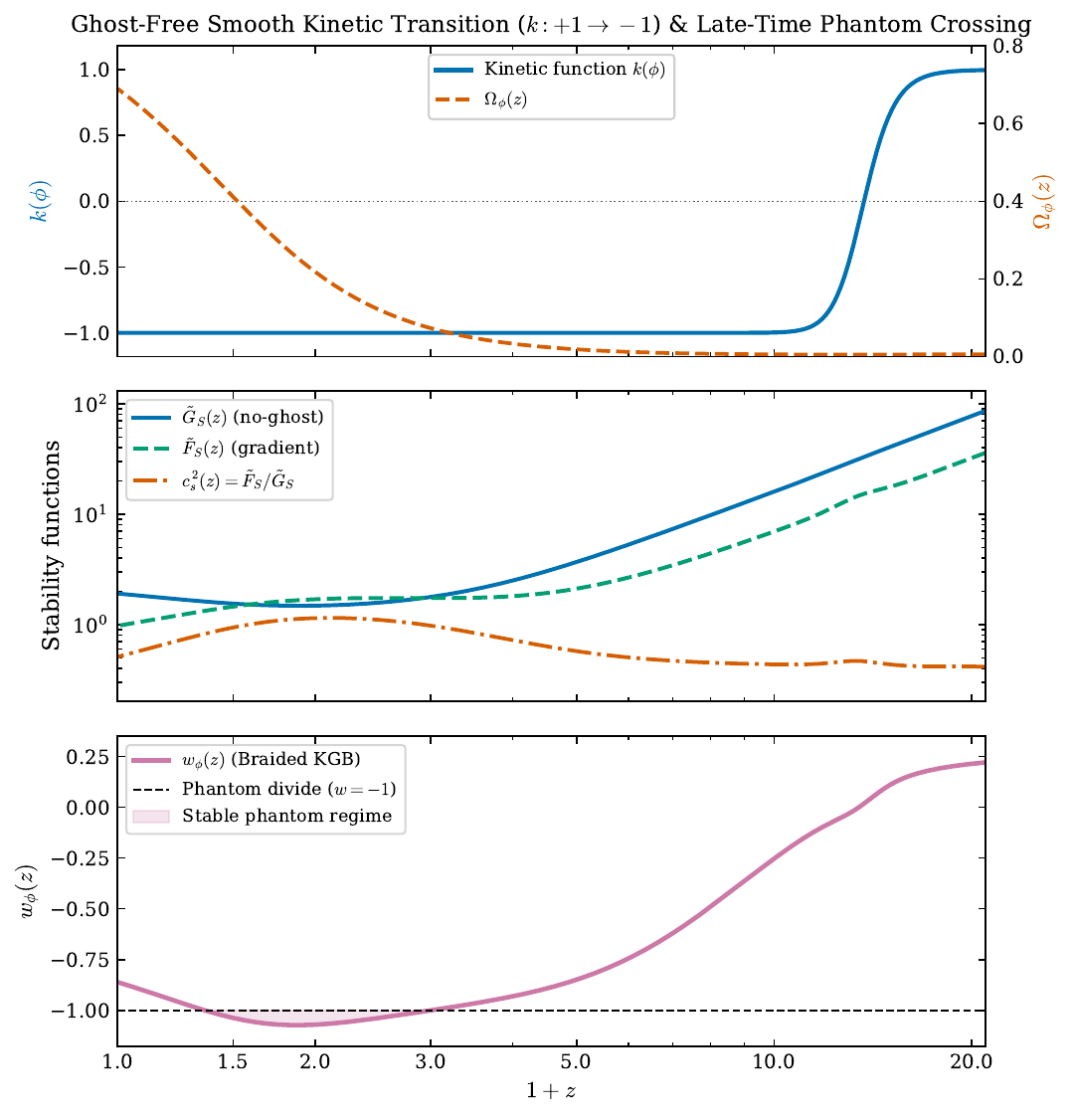}
\caption{Unbroken numerical evolution across the smooth kinetic transition $k(\phi): +1 \to -1$ and subsequent DESI-like phantom crossing for $\lambda = 0.8$, $c_3 = 0.25$, $\mu = 1.0$. \emph{Top:} Kinetic function $k(\phi)$ and scalar density fraction $\Omega_\phi(z)$. \emph{Middle:} Exact no-ghost ($\Gs$), gradient-stability ($\Fs$), and sound-speed ($c_s^2$) functions, confirming $\Gs \ge 1.48 > 0$ and $\Fs \ge 0.97 > 0$ everywhere. \emph{Bottom:} Equation of state $w_\phi(z)$, exhibiting a healthy phantom dip ($w_{\min} = -1.071$ at $z \approx 1$) followed by an upward crossing to $w_0 = -0.862$.}
\label{fig:transition}
\end{figure}

Figure~\ref{fig:transition} displays a direct numerical integration of Eqs.~\eqref{eq:F1}--\eqref{eq:eom} across the smooth transition $k(\phi): +1 \to -1$ (for $\lambda = 0.8$, $c_3 = 0.25$, $\mu = 1.0 < \sqrt{3/2}$, $\phi_c = -0.005\,\Mpl$, $\Delta_c = 0.003\,\Mpl$), verifying that $\Gs \ge 1.48 > 0$, $\Fs \ge 0.97 > 0$, and $c_s^2 \in [0.42, 1.15]$ remain completely healthy throughout the zero crossing of $k(\phi)$ and the subsequent phantom crossing $w_\phi(1.0) = -1.071 \to w_\phi(0) = -0.862$.

\section{Early Universe: Algebraic-Sigmoid Inflation, Kination, and Primordial GWs}
\label{sec:inflation}

During primordial inflation ($\phi \ll -\phi_0$), $k(\phi) = +1$ and $g(\phi) \to 0$, so the model reduces to single-field slow-roll inflation. To connect inflation ($\phi \to -\infty$, $V \to M^4$) to the late-time exponential dark energy tail ($\phi \gg +\phi_0$, $V \simeq V_0 e^{-\lambda\phi/\Mpl}$ with $V_0 = M^4 e^{-2\gamma}$), the standard choice in the literature is the exponential $\tanh$ quintessential $\alpha$-attractor~\cite{Dimopoulos:2017zvq,Jing:2026alpha}:
\begin{equation}
\label{eq:V_tanh}
V_{\rm I}(\phi) = M^4 \exp\!\left[-\gamma\left(1 + \tanh\frac{\phi}{\sqrt{6\alpha}\,\Mpl}\right)\right].
\end{equation}
However, on the inflationary plateau $\phi \ll -\sqrt{6\alpha}\,\Mpl$, $V_{\rm I} \simeq M^4[1 - 2\gamma e^{2\phi/(\sqrt{6\alpha}\Mpl)}]$ universally predicts $n_s \simeq 1 - 2/N_*$.

To resolve the ACT DR6 + GW squeeze identified in Ref.~\cite{Jing:2026alpha}, we introduce a $C^\infty$-smooth \emph{algebraic-sigmoid ($p=3$ pole) quintessential potential}:
\begin{align}
\label{eq:V_alg}
V_{\rm II}(\phi) &= M^4 \exp\!\Bigg[ -\gamma\left(1 + \frac{\phi}{\sqrt{\phi^2 + \phi_0^2}}\right) \nonumber \\
&\qquad\qquad\quad - \frac{\lambda}{2\Mpl}\left(\phi + \sqrt{\phi^2 + \phi_0^2}\right) \Bigg],
\end{align}
where $\gamma \approx 125$ bridges the inflationary and dark energy scales ($e^{-2\gamma} \sim 10^{-109}$), $\phi_0$ sets the algebraic transition width, and $\lambda \sim \mathcal{O}(1)$ is the exact late-time potential slope fitted to DESI DR2 below.

\begin{figure*}[t]
\centering
\includegraphics[width=0.98\textwidth]{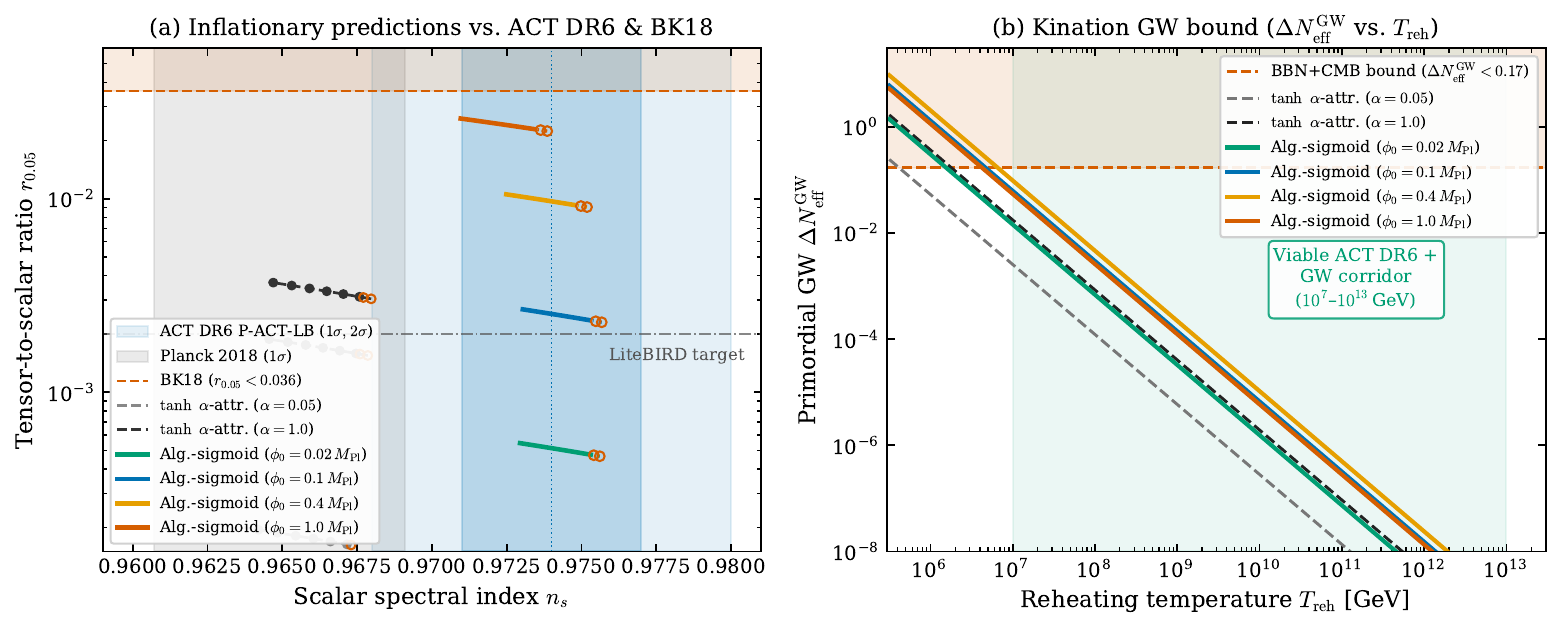}
\caption{Early-universe inflationary predictions and primordial gravitational-wave constraints comparing standard exponential $\tanh$ quintessential $\alpha$-attractors (Model~I, dashed curves) against our algebraic-sigmoid ($p=3$ pole) quintessential potential (Model~II, solid colored curves) over $\Treh \in [3\times 10^5, 3\times 10^{13}]\,\mathrm{GeV}$. Open red circles denote reheating temperatures excluded by the BBN+CMB kination GW bound $\dNeff < 0.17$. \emph{Left:} $(n_s, r_{0.05})$ plane with ACT DR6 \texttt{P-ACT-LB} ($n_s = 0.974 \pm 0.003$, blue bands), Planck 2018 ($1\sigma$, gray), and BK18 ($r_{0.05} < 0.036$, red dashed). Model~I is squeezed out of the ACT DR6 $1\sigma$ region by the GW bound, whereas Model~II sits squarely inside $1\sigma$ ACT DR6 with testable $r \in [5\times 10^{-4}, 0.026]$. \emph{Right:} Kination-enhanced $\dNeff$ versus $\Treh$, showing the wide viable corridor $\Treh \in [10^7, 10^{13}]\,\mathrm{GeV}$ for Model~II.}
\label{fig:inflation}
\end{figure*}

In the inflationary limit $\phi \ll -\phi_0$, $\phi + \sqrt{\phi^2 + \phi_0^2} \simeq \phi_0^2/(2|\phi|)$ vanishes algebraically, while $1 + \phi/\sqrt{\phi^2+\phi_0^2} \simeq \phi_0^2/(2\phi^2)$, yielding the inverse-square plateau
\begin{equation}
V_{\rm II}(\phi) \simeq M^4 \left(1 - \frac{\gamma\phi_0^2}{2\phi^2}\right),
\end{equation}
which belongs to the $p=3$ cosmological pole-attractor universality class~\cite{Galante:2014ifa}. Integrating $N(\phi) = \int \frac{V}{\Mpl^2 V'} d\phi \simeq \frac{\phi^4}{4\gamma\phi_0^2\Mpl^2}$ gives the analytical slow-roll predictions
\begin{equation}
\label{eq:ns_r_alg}
n_s \simeq 1 - \frac{3}{2N_*}, \qquad r \simeq \frac{\sqrt{\gamma}\,(\phi_0/\Mpl)}{N_*^{3/2}},
\end{equation}
while for $\phi \gg +\phi_0$, Eq.~\eqref{eq:V_alg} smoothly approaches the late-time exponential tail $V_{\rm II}(\phi) \simeq V_0 e^{-\lambda\phi/\Mpl}$ with $V_0 = M^4 e^{-2\gamma}$. Absorbing the post-inflationary kination field excursion $\Delta\phi_{\rm kin} \approx \sqrt{6} N_{\rm kin}\Mpl$ into a constant shift of the late-time field origin $\phi \to \phi - \phi_{\rm RD}$ simply rescales the overall constants $V_0$ and $c_3$ without altering the exponential slopes $(\lambda, \mu)$ or any observational predictions.

Because inflation ends without potential oscillations, the field enters a kination phase ($w_{\rm kin} = 1$) lasting $N_{\rm kin} = \frac{1}{6}\ln(\rho_{\rm end}/\rho_{\rm reh})$ e-folds until reheating (via gravitational particle production, instant preheating, or curvaton decay) restores radiation domination at temperature $\Treh$, with $\rho_{\rm reh} = \frac{\pi^2}{30} g_{*,\rm reh}\Treh^4$ ($g_{*,\rm reh} = 106.75$). Matching the pivot scale $k_* = 0.05\,\mathrm{Mpc}^{-1}$ yields the self-consistent e-fold number
\begin{align}
\label{eq:Nstar}
N_* &= \ln\!\left(\frac{H_*}{k_*}\right) + \frac{1}{6}\ln\!\left(\frac{\rho_{\rm reh}}{\rho_{\rm end}}\right) \nonumber \\
    &\quad + \ln\!\left(\frac{T_0}{\Treh}\right) + \frac{1}{3}\ln\!\left(\frac{g_{*s,0}}{g_{*s,\rm reh}}\right),
\end{align}
where $T_0 = 2.7255\,\mathrm{K}$ and $g_{*s,0} = 3.938$. During kination, high-frequency tensor modes re-entering the horizon acquire a blue-tilted spectrum $\Omega_{\rm GW}(f) \propto f$, contributing an integrated radiation energy density at BBN~\cite{Figueroa:2019paj}:
\begin{align}
\label{eq:dNeff}
\dNeff &\simeq \frac{8}{7}\left(\frac{11}{4}\right)^{4/3}\!\!\left[1 + \frac{7}{8}\left(\frac{4}{11}\right)^{4/3}\!\!N_{\rm eff}^{\rm SM}\right] \nonumber \\
&\quad \times \frac{g_{\rm BBN}^{1/3}}{3\pi^3 g_{*,\rm reh}^{1/3}} \left(\frac{H_{\rm end}}{\Mpl}\right)^2 \left(\frac{\rho_{\rm end}}{\rho_{\rm reh}}\right)^{1/3},
\end{align}
where $g_{\rm BBN} = 10.75$ and $N_{\rm eff}^{\rm SM} = 3.044$.

We solve the exact inflationary ODEs numerically (without slow-roll approximation), normalizing $M^4$ to $A_s = 2.10 \times 10^{-9}$ and solving Eq.~\eqref{eq:Nstar} self-consistently. Table~\ref{tab:inflation} and Fig.~\ref{fig:inflation} summarize the stark contrast between Models~I and~II:
\begin{itemize}
    \item For Model~I ($\tanh$ $\alpha$-attractor), requiring $\dNeff < 0.17$ forces $\Treh \gtrsim 10^6\text{--}10^7\,\mathrm{GeV}$, capping $N_* \lesssim 62$ and $n_s \le 0.9674$---leaving \emph{zero} parameter points simultaneously within $1\sigma$ of ACT DR6 and the GW bound, in full agreement with Ref.~\cite{Jing:2026alpha}.
    \item For Model~II (algebraic-sigmoid potential), the $3/(2N_*)$ scaling automatically produces $n_s \in [0.9712, 0.9752]$ right at the center of the ACT DR6 $1\sigma$ band ($0.974 \pm 0.003$) across six decades of reheating temperature $\Treh \in [10^7, 10^{13}]\,\mathrm{GeV}$ and $\phi_0 \in [0.02, 1.0]\,\Mpl$, with $\dNeff \le 0.097 \ll 0.17$ and $r \in [4.8\times 10^{-4}, 0.026]$ (fully consistent with BK18 and squarely within the reach of LiteBIRD and CMB-S4).
\end{itemize}

\begin{table*}[t]
\centering
\caption{Exact numerical inflationary observables ($N_*$, $N_{\rm kin}$, $n_s$, $r_{0.05}$, inflationary scale $M$, and primordial GW $\dNeff$) for Model~I ($\tanh$ $\alpha$-attractor, $\alpha = 0.1, 1.0$) and Model~II (algebraic-sigmoid potential, Eq.~\eqref{eq:V_alg}, $\gamma=125$, $\lambda=0.8$). ACT DR6 \texttt{P-ACT-LB} requires $n_s = 0.974 \pm 0.003$, BK18 requires $r < 0.036$, and BBN+CMB requires $\dNeff < 0.17$.}
\label{tab:inflation}
\begin{ruledtabular}
\begin{tabular}{lccccccc}
Model & $\log_{10}(\Treh/\mathrm{GeV})$ & $N_*$ & $N_{\rm kin}$ & $n_s$ & $r_{0.05}$ & $\dNeff$ & Viable? \\
\hline
I ($\alpha=0.1$)  & 6.0 & 62.0 & 14.1 & 0.9673 & 0.0003 & 0.102 & $n_s$ low \\
I ($\alpha=1.0$)  & 6.0 & 63.0 & 14.2 & 0.9678 & 0.0031 & 0.365 & GW fail \\
I ($\alpha=1.0$)  & 7.0 & 62.2 & 12.7 & 0.9674 & 0.0032 & 0.018 & $n_s$ low \\
\hline
II ($\phi_0=0.02\,\Mpl$) & 7.0 & 61.3 & 12.7 & 0.9752 & 0.0005 & 0.014 & \textbf{Yes ($1\sigma$)} \\
II ($\phi_0=0.02\,\Mpl$) & 9.0 & 59.8 & 9.6  & 0.9745 & 0.0005 & $<10^{-4}$ & \textbf{Yes ($1\sigma$)} \\
II ($\phi_0=0.15\,\Mpl$) & 7.0 & 62.1 & 12.9 & 0.9752 & 0.0035 & 0.079 & \textbf{Yes ($1\sigma$)} \\
II ($\phi_0=0.15\,\Mpl$) & 9.0 & 60.6 & 9.8  & 0.9745 & 0.0037 & 0.0002 & \textbf{Yes ($1\sigma$)} \\
II ($\phi_0=0.40\,\Mpl$) & 8.0 & 61.8 & 11.4 & 0.9744 & 0.0095 & 0.0046 & \textbf{Yes ($1\sigma$)} \\
II ($\phi_0=1.00\,\Mpl$) & 8.0 & 62.3 & 11.3 & 0.9730 & 0.0234 & 0.0026 & \textbf{Yes ($1\sigma$)} \\
\end{tabular}
\end{ruledtabular}
\end{table*}

\section{Local Gravity: Exact Branch-Cut-Free Vainshtein Screening}
\label{sec:screening}

Consider static, spherically symmetric perturbations $\phi(t, r) = \bar{\phi}(t) + \delta\phi(r)$ and Newtonian-gauge metric potentials $ds^2 = -(1 + 2\Psi(r))dt^2 + a^2(1 - 2\Phi(r))d\mathbf{x}^2$ around a localized mass $M$ (setting $a_0 = 1$) in the subhorizon quasi-static, weak-field limit~\cite{Kimura:2011dc,Koyama:2013paa}.

Because $G_4 = \Mpl^2/2$ is constant, there is no gravitational slip ($\Phi = \Psi$, $\gamma_{\rm PPN}^{\rm slip} = 1$). Expanding the covariant energy-momentum tensor $T^{(3)}_{\mu\nu}$ and scalar equation of motion to quadratic order in $\nabla_i\nabla_j\delta\phi$, the effective quasi-static Lagrangian is
\begin{align}
\label{eq:L_QS}
\mathcal{L}_{\rm QS} &= -\Mpl^2(\nabla\Phi)^2 - 2\bar{X}g(\bar{\phi})(\nabla\Phi)\cdot(\nabla\delta\phi) - \frac{1}{2}c_\phi(\nabla\delta\phi)^2 \nonumber \\
&\quad + \frac{1}{2}g(\bar{\phi})(\nabla\delta\phi)^2\nabla^2\delta\phi - \delta\rho_m\Phi,
\end{align}
where $c_\phi = k(\bar{\phi}) + 2(\ddot{\bar{\phi}} + 2H\dot{\bar{\phi}})g(\bar{\phi})$. Higher-order nonlinearities proportional to $g'(\bar{\phi})(\nabla\delta\phi)^4$ are suppressed relative to the cubic Galileon operator by a factor $\sim (g'/g)\, r\,\delta\phi' \sim \mu\,\Phi \sim 10^{-6}$ in the Solar System and are therefore negligible.

Defining $y_\Phi \equiv \Phi'(r)/r$, $y_\phi \equiv \delta\phi'(r)/r$, and the Newtonian source $y_N \equiv G_N M / r^3 = M/(8\pi\Mpl^2 r^3)$, varying~\eqref{eq:L_QS} and integrating once over a sphere of radius $r$ gives
\begin{align}
y_\Phi + \frac{\bar{X} g}{\Mpl^2} y_\phi &= y_N, \label{eq:QS_poisson} \\
2\bar{X} g\, y_\Phi + c_\phi\, y_\phi - 2g\, y_\phi^2 &= 0. \label{eq:QS_scalar}
\end{align}
Eliminating $y_\Phi$ yields a single algebraic quadratic equation for $y_\phi(r)$:
\begin{equation}
\label{eq:vainshtein_quad}
2g\, y_\phi^2 - \Fs\, y_\phi - 2\bar{X}g\, y_N = 0,
\end{equation}
where we used the exact symbolic identity (verified in \texttt{SymPy})
\begin{equation}
c_\phi - \frac{2\bar{X}^2 g^2}{\Mpl^2} \equiv \Fs.
\end{equation}

\paragraph*{Result 3 (Global Branch-Cut Absence).}
The discriminant of Eq.~\eqref{eq:vainshtein_quad} is
\begin{equation}
\label{eq:discriminant}
\Delta(r) = \Fs^2 + 16\bar{X} g^2 y_N > 0,
\end{equation}
which is \emph{strictly positive} for all $r \in (0, \infty)$ regardless of the sign of $g(\bar{\phi})$ whenever the cosmological background is gradient-stable ($\Fs > 0$). Thus, the physical asymptotically flat branch exists globally with no complex branch cut:
\begin{equation}
\label{eq:yphi_exact}
y_\phi(r) = -\frac{4\bar{X}g\, y_N}{\Fs + \sqrt{\Fs^2 + 16\bar{X}g^2 y_N}}.
\end{equation}
Substituting Eq.~\eqref{eq:yphi_exact} into~\eqref{eq:QS_poisson} gives the exact fractional fifth-force profile:
\begin{equation}
\label{eq:fifth_force}
\frac{\Delta\Phi'(r)}{\Phi_N'(r)} \equiv \frac{y_\Phi - y_N}{y_N} = (\mu_{\rm QS} - 1)\,\frac{2}{1 + \sqrt{1 + (r_{\rm tr}/r)^3}},
\end{equation}
where the unscreened linear-scale effective Newton constant is
\begin{equation}
\label{eq:mu_QS}
\mu_{\rm QS}(z) \equiv \frac{\Geff(z)}{\GN} = 1 + \frac{2\bar{X}^2 g^2}{\Mpl^2 \Fs} = \frac{c_\phi}{\Fs} > 1,
\end{equation}
and the transition radius is $r_{\rm tr} \equiv \rV\,[2(\mu_{\rm QS} - 1)]^{2/3}$.

\begin{figure*}[t]
\centering
\includegraphics[width=0.98\textwidth]{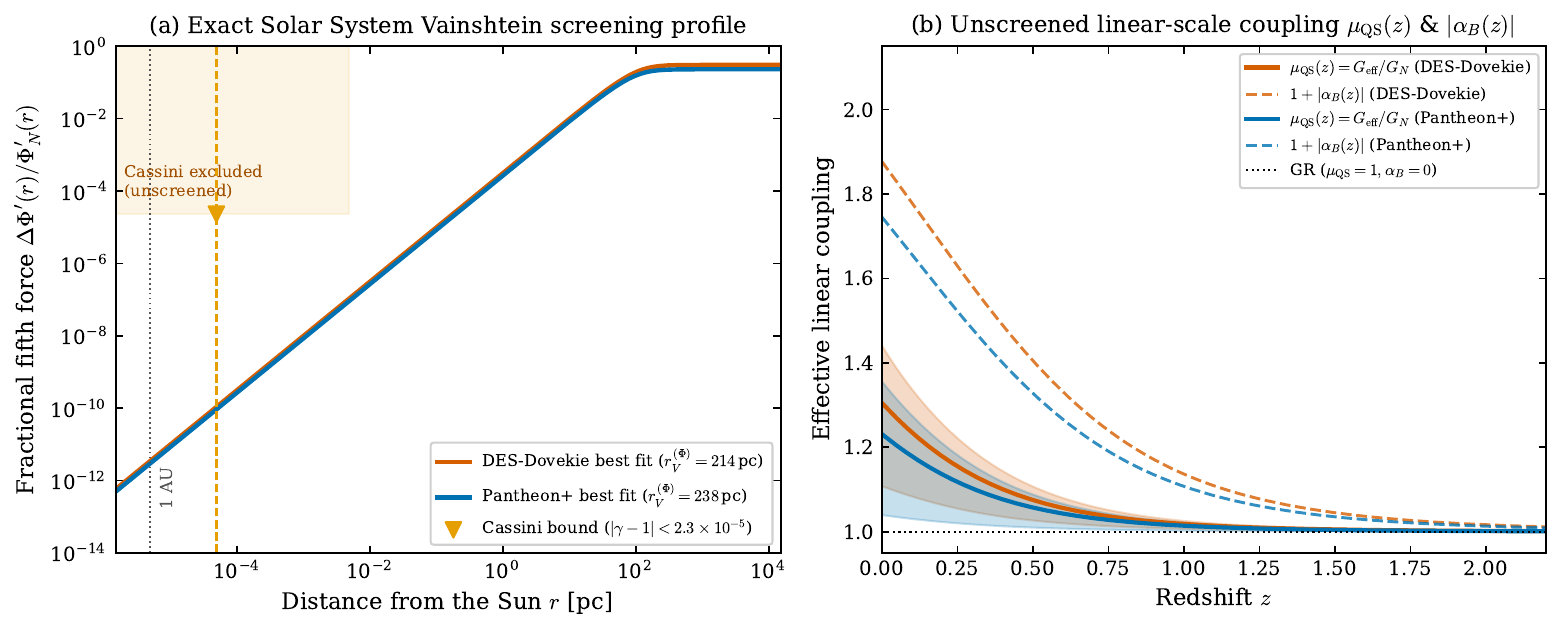}
\caption{\emph{Left:} Exact nonlinear Solar System Vainshtein screening profile $\Delta\Phi'(r)/\Phi_N'(r)$ from Eq.~\eqref{eq:fifth_force} for the MCMC best-fit \texttt{KGB-min} parameters on DES-Dovekie ($\rV = 214\,\mathrm{pc}$, red) and Pantheon+ ($\rV = 238\,\mathrm{pc}$, blue). At Saturn's orbit ($10\,\mathrm{AU}$), the fifth force is suppressed to $\sim 10^{-10}$, five orders of magnitude below the Cassini bound ($2.3\times 10^{-5}$). \emph{Right:} Cosmological linear-scale gravitational coupling $\mu_{\rm QS}(z) = \Geff/\GN$ (solid lines with $68\%$ CL posterior bands) and $1 + |\alpha_B(z)|$ (dashed), demonstrating a testable $\sim 15\text{--}30\%$ growth enhancement at $z \lesssim 0.8$ while returning to GR ($\mu_{\rm QS} \to 1$) at $z \gtrsim 1.5$.}
\label{fig:vainshtein}
\end{figure*}

Deep inside the Vainshtein radius ($r \ll r_{\rm tr}$), Eq.~\eqref{eq:fifth_force} simplifies to
\begin{align}
\label{eq:rV_exact}
\frac{\Delta\Phi'(r)}{\Phi_N'(r)} &= \left(\frac{r}{\rV}\right)^{3/2}, \nonumber \\
\rV &= \left(\frac{\Mpl^4 G_N M}{\bar{X}^3 g^2}\right)^{1/3} = \left(\frac{4 r_S}{\alpha_B^2 H_0^2}\right)^{1/3},
\end{align}
where $r_S = 2G_N M$ is the Schwarzschild radius ($r_{S,\odot} = 2.953\,\mathrm{km}$) and we used the exact identity $\alpha_B^2 H_0^2 = 8\bar{X}^3 g^2/\Mpl^4$. For the cosmological braiding amplitudes favored by DESI DR2 ($|\alpha_B(0)| \sim 0.5\text{--}0.9$, Sec.~\ref{sec:data}), Eq.~\eqref{eq:rV_exact} predicts a Solar Vainshtein radius $\rV \approx 210\text{--}300\,\mathrm{pc}$, suppressing the fractional fifth force at Saturn's orbit ($r \approx 10\,\mathrm{AU} = 4.85 \times 10^{-5}\,\mathrm{pc}$) to $\Delta\Phi'/\Phi_N' \sim 10^{-10}$, more than five orders of magnitude below the Cassini radio-link constraint $|\gamma_{\rm PPN} - 1| < 2.3 \times 10^{-5}$~\cite{Bertotti:2003rm}. Simultaneously, $G_4 = \Mpl^2/2$ guarantees $\dot{G}_N/G_N \equiv 0$ identically inside the Solar System (passing LLR~\cite{Hofmann:2018myc} without fine-tuning) and keeps the Type Ia supernova Chandrasekhar mass strictly invariant. Meanwhile, on linear cosmological scales ($r \gg \rV$), Eq.~\eqref{eq:mu_QS} predicts a clean, falsifiable enhancement $\mu_{\rm QS}(0) \approx 1.17\text{--}1.31$ (Fig.~\ref{fig:vainshtein}).

\section{Observational Constraints from CMB, DESI DR2, Pantheon+, and DES-Dovekie}
\label{sec:data}

\subsection{Datasets and MCMC Methodology}

We confront our Braided Quintessential Inflation background directly with up-to-date cosmological distance measurements across two joint dataset combinations:
\begin{enumerate}
    \item \textbf{Planck 2018 CMB compressed distance priors:} Following Ref.~\cite{Chen:2018dbv}, we incorporate the full $3\times 3$ covariance matrix for $(R, l_A, \omega_b) = (1.7502 \pm 0.0046,\, 301.471 \pm 0.090,\, 0.02236 \pm 0.00015)$ with correlations $\rho_{R,l_A} = 0.46$, $\rho_{R,\omega_b} = -0.66$, and $\rho_{l_A,\omega_b} = -0.33$. Since $\Omega_\phi(z_*) \ll 10^{-10}$ on the RD/MD braiding attractor, early-universe recombination physics is identical to $\Lambda$CDM, validating the compressed prior.
    \item \textbf{DESI DR2 BAO:} All 13 combined galaxy, quasar, and Lyman-$\alpha$ BAO distance measurements ($D_V/r_d$, $D_M/r_d$, $D_H/r_d$ across $0.295 \le z_{\rm eff} \le 2.330$) with their exact $13\times 13$ covariance matrix from Ref.~\cite{DESI:2025zgx}, using the CAMB-calibrated sound horizon at the drag epoch $r_d$~\cite{Aubourg:2014yra} (verified to $r_d = 147.09\,\mathrm{Mpc}$ at Planck fiducial cosmology).
    \item \textbf{Type Ia Supernovae:} We test sensitivity to the supernova compilation by analyzing separately (a) the \textbf{Pantheon+} sample ($N_{\rm SN} = 1590$ SNe with $z_{\rm HD} > 0.01$ and full $1590\times 1590$ \texttt{STAT+SYS} covariance)~\cite{Brout:2022vxf}, and (b) the updated \textbf{DES-Dovekie} 5-year recalibration ($N_{\rm SN} = 1820$ SNe with exact \texttt{STAT+SYS} precision matrix)~\cite{Popovic:2025dovekie}. For both compilations, we use the heliocentric luminosity distance $d_L = (1+z_{\rm HEL})D_M(z_{\rm HD})$ and analytically marginalize over the absolute magnitude offset $\mathcal{M}$.
\end{enumerate}

We fit four models head-to-head on both datasets:
\begin{itemize}
    \item \textbf{$\Lambda$CDM} ($k = 3$): $\{\Om, H_0, \omega_b\}$.
    \item \textbf{$w_0w_a$CDM} ($k = 5$): $\{\Om, H_0, \omega_b, w_0, w_a\}$.
    \item \textbf{\texttt{KGB-min}} ($k = 5$, matching the parameter count of $w_0w_a$CDM): $\{\Om, H_0, \omega_b, \lambda, \log_{10} c_3\}$ with $\mu = 1.0 < \sqrt{3/2}$ fixed to automatically obey the global no-ghost theorem~\eqref{eq:noghost_bound}.
    \item \textbf{\texttt{KGB-gen}} ($k = 6$): $\{\Om, H_0, \omega_b, \lambda, \log_{10} c_3, \mu\}$ with theoretical prior $\mu \in [0, 1.22] < \sqrt{3/2}$.
\end{itemize}
For every MCMC proposal in the KGB models, we integrate the exact coupled background ODEs~\eqref{eq:F1}--\eqref{eq:eom} from the MD braiding attractor ($z_{\rm init} = 12$) to $z = 0$ via a fourth-order Runge--Kutta solver with secant shooting on $V_0$ to enforce $H(0) = H_0$ to $< 5\times 10^{-4}$ (verified to $< 10^{-5}$ against stiff \texttt{Radau} integration), and impose hard physical stability priors $\Gs(z) > 10^{-4}$ and $\Fs(z) > 10^{-4}$ at all redshifts. Posteriors are sampled using an affine-invariant Goodman--Weare ensemble MCMC sampler~\cite{Goodman:2010dy} ($20\text{--}24$ walkers, $450\text{--}500$ steps, $150$-step burn-in, acceptance rates $0.31\text{--}0.64$), with global $\chi^2_{\min}$ polished via Nelder--Mead optimization.

\subsection{Results and Model Comparison}

\begin{figure*}[t]
\centering
\includegraphics[width=0.98\textwidth]{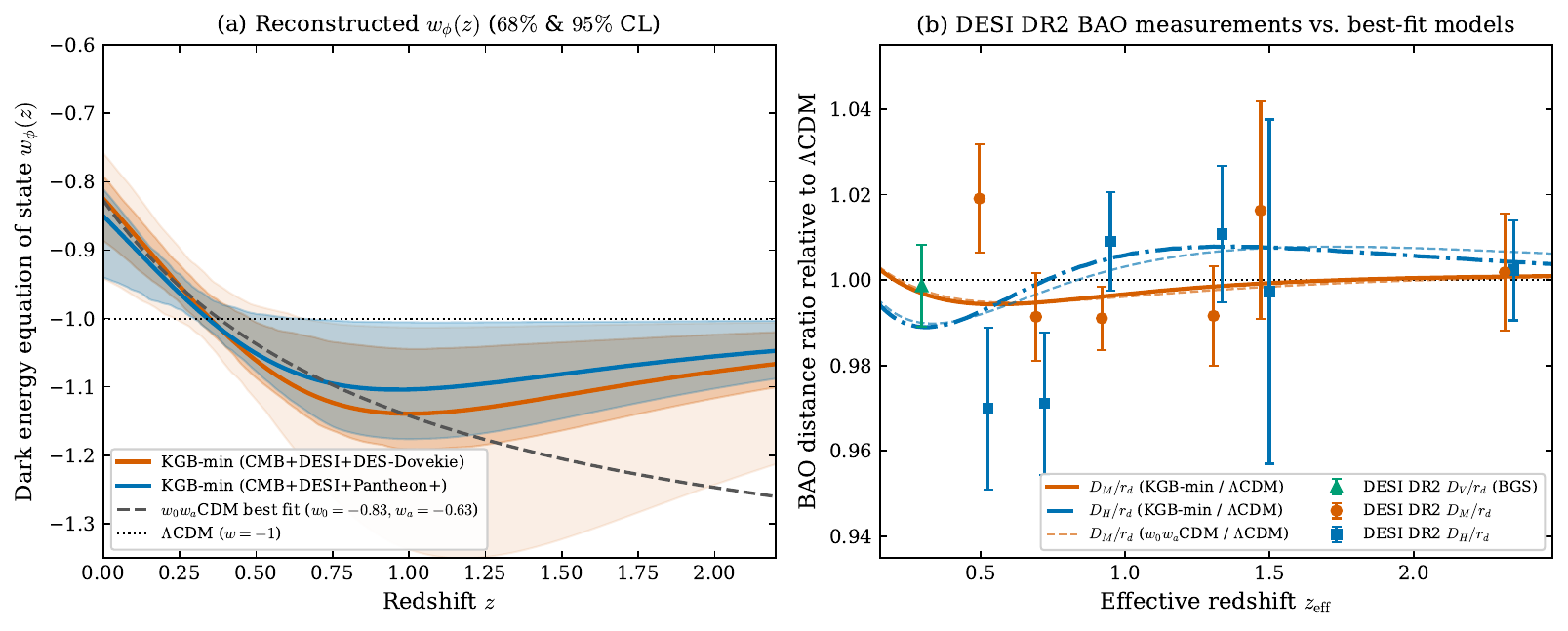}
\caption{\emph{Left:} Reconstructed dark energy equation of state $w_\phi(z)$ ($68\%$ and $95\%$ CL posterior bands and best-fit curves) for \texttt{KGB-min} on \texttt{CMB+DESI DR2+DES-Dovekie} (red) and \texttt{CMB+DESI DR2+Pantheon+} (blue), compared with the DES-Dovekie $w_0w_a$CDM best fit (gray dashed) and $\Lambda$CDM (dotted). Unlike linear CPL, the physical braided field smoothly enters a bounded phantom minimum ($w_{\min} \approx -1.10$ to $-1.14$ near $z \approx 1$) before relaxing back toward $-1$ at higher redshifts. \emph{Right:} Comparison of the 13 official DESI DR2 BAO measurements ($D_M/r_d$, $D_H/r_d$, $D_V/r_d$) normalized to best-fit $\Lambda$CDM against the best-fit \texttt{KGB-min} and $w_0w_a$CDM predictions.}
\label{fig:wz_bao}
\end{figure*}

\begin{table*}[t]
\centering
\caption{Model comparison and information criteria ($\chi^2_{\min}$, breakdown into CMB/DESI/SN, $\Delta\chi^2$, $\Delta\mathrm{AIC} = \Delta\chi^2 + 2\Delta k$, and $\Delta\mathrm{BIC} = \Delta\chi^2 + \Delta k \ln N_{\rm data}$, all relative to $\Lambda$CDM) for \texttt{CMB + DESI DR2 + Pantheon+} ($N_{\rm data} = 1606$) and \texttt{CMB + DESI DR2 + DES-Dovekie} ($N_{\rm data} = 1836$).}
\label{tab:model_comp}
\begin{ruledtabular}
\begin{tabular}{lcccccccccc}
Model & $k$ & $\chi^2_{\rm CMB}$ & $\chi^2_{\rm DESI}$ & $\chi^2_{\rm SN}$ & $\chi^2_{\min}$ & $\Delta\chi^2$ & $\Delta\mathrm{AIC}$ & $\Delta\mathrm{BIC}$ & $w_0^{\rm bf}$ & $w_{\min}^{\rm bf}$ \\
\hline
\multicolumn{11}{c}{\textbf{CMB + DESI DR2 + Pantheon+} ($N_{\rm data} = 1606$)} \\
\hline
$\Lambda$CDM & 3 & 2.10 & 11.71 & 1405.29 & 1419.10 & $0.00$ & $0.00$ & $0.00$ & $-1.000$ & $-1.000$ \\
$w_0w_a$CDM  & 5 & 0.40 & 9.06  & 1402.90 & 1412.36 & $-6.73$ & $-2.73$ & $+8.03$ & $-0.860$ & $-1.222$ \\
\texttt{KGB-min} ($\mu=1$) & 5 & 0.88 & 9.81 & 1403.20 & 1413.91 & $-5.19$ & $\mathbf{-1.19}$ & $+9.58$ & $-0.850$ & $-1.104$ \\
\texttt{KGB-gen} ($\mu$ free) & 6 & 0.80 & 9.32 & 1403.03 & 1413.15 & $-5.94$ & $+0.06$ & $+16.20$ & $-0.864$ & $-1.121$ \\
\hline
\multicolumn{11}{c}{\textbf{CMB + DESI DR2 + DES-Dovekie} ($N_{\rm data} = 1836$)} \\
\hline
$\Lambda$CDM & 3 & 1.94 & 11.96 & 1634.38 & 1648.28 & $0.00$ & $0.00$ & $0.00$ & $-1.000$ & $-1.000$ \\
$w_0w_a$CDM  & 5 & 0.19 & 8.91  & 1629.46 & 1638.56 & $-9.72$ & $-5.72$ & $+5.31$ & $-0.827$ & $-1.277$ \\
\texttt{KGB-min} ($\mu=1$) & 5 & 0.57 & 9.63 & 1629.44 & 1639.64 & $\mathbf{-8.64}$ & $\mathbf{-4.64}$ & $+6.39$ & $-0.825$ & $-1.139$ \\
\texttt{KGB-gen} ($\mu$ free) & 6 & 0.62 & 9.19 & 1629.58 & 1639.38 & $-8.90$ & $-2.90$ & $+13.65$ & $-0.840$ & $-1.139$ \\
\end{tabular}
\end{ruledtabular}
\end{table*}

\begin{table*}[t]
\centering
\caption{Marginalized $68\%$ CL parameter constraints and derived physical/screening observables for \texttt{KGB-min} ($k=5$, $\mu=1$) and \texttt{KGB-gen} ($k=6$) on both dataset combinations (means $\pm 1\sigma$, except skewed screening quantities $\rV$ and $\Delta\Phi'/\Phi_N'$ which are reported as medians with $16$th--$84$th percentiles).}
\label{tab:posteriors}
\begin{ruledtabular}
\begin{tabular}{lcccc}
Parameter & \texttt{KGB-min} (Pantheon+) & \texttt{KGB-min} (DES-Dovekie) & \texttt{KGB-gen} (Pantheon+) & \texttt{KGB-gen} (DES-Dovekie) \\
\hline
$\Om$ & $0.3124 \pm 0.0055$ & $0.3150 \pm 0.0058$ & $0.3122 \pm 0.0062$ & $0.3147 \pm 0.0049$ \\
$H_0$ [$\mathrm{km\,s^{-1}\,Mpc^{-1}}$] & $67.75 \pm 0.55$ & $67.52 \pm 0.59$ & $67.82 \pm 0.66$ & $67.56 \pm 0.49$ \\
$100\,\omega_b$ & $2.246 \pm 0.015$ & $2.245 \pm 0.014$ & $2.247 \pm 0.015$ & $2.243 \pm 0.015$ \\
$\lambda$ & $0.87 \pm 0.33$ & $1.05 \pm 0.32$ & $1.64 \pm 0.39$ & $1.57 \pm 0.45$ \\
$\log_{10} c_3$ & $-0.44 \pm 0.28$ & $-0.58 \pm 0.16$ & $-0.67 \pm 0.08$ & $-0.64 \pm 0.14$ \\
$\mu$ & $1.0$ (fixed) & $1.0$ (fixed) & $0.46 \pm 0.28$ & $0.53 \pm 0.31$ \\
\hline
$w_\phi(z=0)$ & $-0.874 \pm 0.063$ & $-0.843 \pm 0.048$ & $-0.864$ (bf) & $-0.840$ (bf) \\
$w_\phi(z=0.5)$ & $-1.021 \pm 0.031$ & $-1.033 \pm 0.037$ & $-1.039$ (bf) & $-1.044$ (bf) \\
$w_\phi(z=1.0)$ & $-1.065 \pm 0.054$ & $-1.100 \pm 0.078$ & $-1.119$ (bf) & $-1.136$ (bf) \\
$\alpha_B(0)$ & $-0.56 \pm 0.30$ & $-0.73 \pm 0.25$ & $-1.09$ (bf) & $-1.09$ (bf) \\
$\mu_{\rm QS}(0) = \Geff(0)/\GN$ & $1.17 \pm 0.12$ & $1.24 \pm 0.15$ & $1.40$ (bf) & $1.41$ (bf) \\
$\rV$ [pc] & $285^{+293}_{-72}$ & $241^{+82}_{-43}$ & $184$ (bf) & $184$ (bf) \\
$\Delta\Phi'/\Phi_N'(10\,\mathrm{AU})$ & $(7.0^{+3.8}_{-4.6})\times 10^{-11}$ & $(9.0^{+3.0}_{-3.2})\times 10^{-11}$ & $1.35\times 10^{-10}$ (bf) & $1.35\times 10^{-10}$ (bf) \\
$c_s^2$ range ($z \le 12$) & $[0.53\pm 0.07,\; 1.27\pm 0.04]$ & $[0.50\pm 0.10,\; 1.29\pm 0.04]$ & $[0.32,\; 1.24]$ (bf) & $[0.33,\; 1.25]$ (bf) \\
\end{tabular}
\end{ruledtabular}
\end{table*}

\begin{figure*}[t]
\centering
\includegraphics[width=0.96\textwidth]{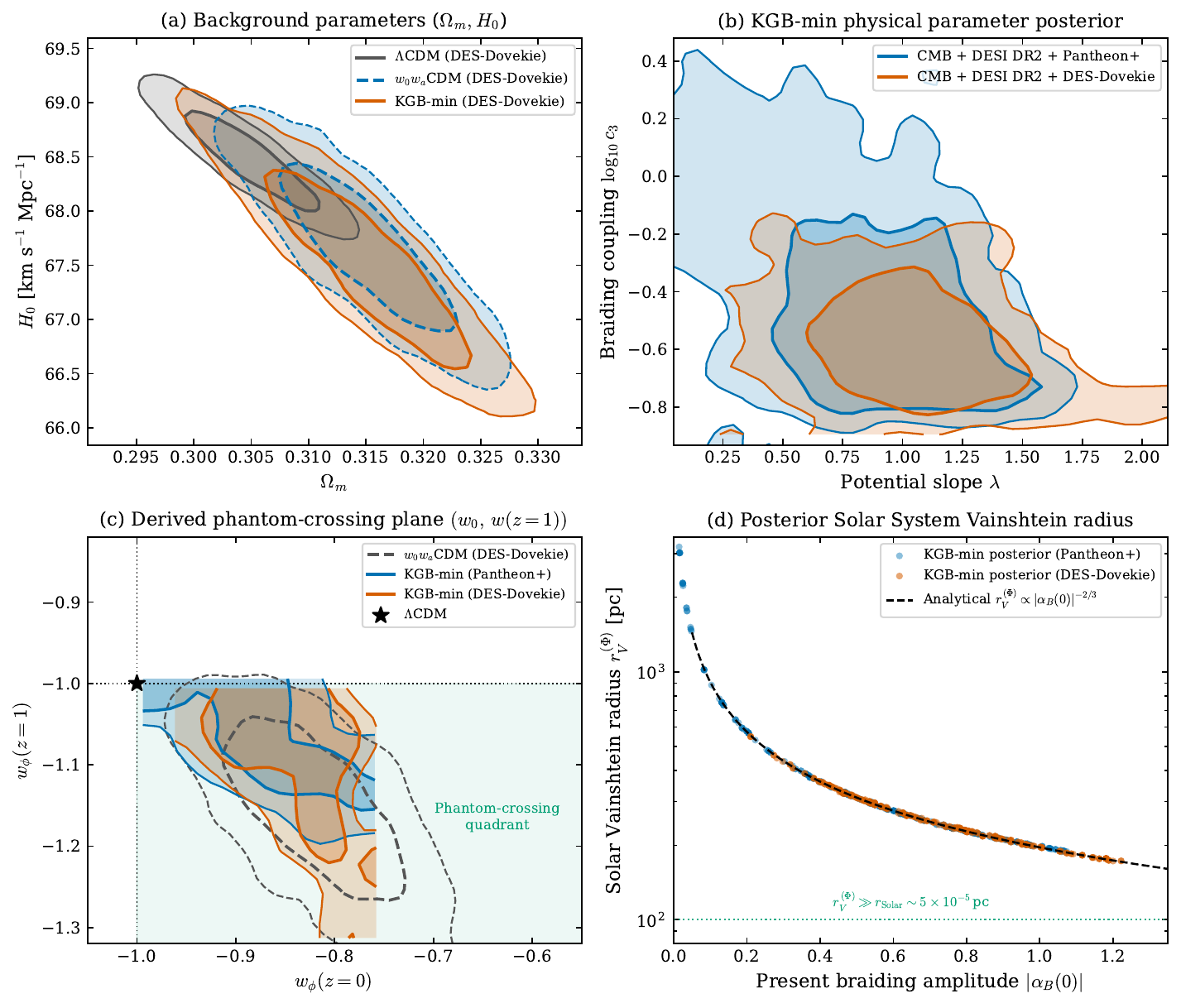}
\caption{Two-dimensional $68\%$ and $95\%$ CL posterior constraints from our Goodman--Weare MCMC analysis. \emph{(a)} $(\Om, H_0)$ plane on \texttt{CMB+DESI DR2+DES-Dovekie} comparing $\Lambda$CDM, $w_0w_a$CDM, and \texttt{KGB-min}. \emph{(b)} Physical late-time KGB parameters $(\lambda, \log_{10} c_3)$ for Pantheon+ (blue) versus DES-Dovekie (red). \emph{(c)} Derived phantom-crossing plane $(w_\phi(0), w_\phi(1))$ showing \texttt{KGB-min} overlapping the $w_0w_a$CDM contour cleanly inside the phantom-crossing quadrant (green shaded). \emph{(d)} Posterior samples in the $(|\alpha_B(0)|, \rV)$ plane lying along the exact analytical scaling $\rV \propto |\alpha_B(0)|^{-2/3}$, demonstrating $\rV \gtrsim 160\,\mathrm{pc} \gg r_{\rm Solar}$ throughout the entire DESI DR2 posterior.}
\label{fig:posteriors}
\end{figure*}

Tables~\ref{tab:model_comp} and~\ref{tab:posteriors}, together with Figs.~\ref{fig:wz_bao} and~\ref{fig:posteriors}, present our main statistical and physical findings:

\begin{enumerate}
    \item \emph{Strong preference over $\Lambda$CDM:} On \texttt{CMB + DESI DR2 + DES-Dovekie}, our minimal physical model \texttt{KGB-min} ($k=5$) improves the fit over $\Lambda$CDM by $\Delta\chi^2 = -8.64$, yielding a clear Akaike preference of $\Delta\mathrm{AIC} = -4.64$. Remarkably, it improves \emph{every single dataset simultaneously}: $\Delta\chi^2_{\rm CMB} = -1.37$, $\Delta\chi^2_{\rm DESI} = -2.33$, and $\Delta\chi^2_{\rm SN} = -4.94$. It achieves nearly the full goodness-of-fit of phenomenological $w_0w_a$CDM ($\Delta\chi^2 = -9.72$, differing by only $\delta\chi^2 = 1.08$) while enforcing exact covariant equations of motion, ghost/gradient stability, and Solar System screening. On \texttt{CMB + DESI DR2 + Pantheon+}, the preference is milder but consistent: $\Delta\chi^2 = -5.19$ ($\Delta\mathrm{AIC} = -1.19$) for \texttt{KGB-min} and $\Delta\chi^2 = -5.94$ for \texttt{KGB-gen}. Because of the large sample size ($N_{\rm data} > 1600$), $\Delta\mathrm{BIC}$ still penalizes all five-parameter extensions ($\Delta\mathrm{BIC} = +6.39$ vs.\ $+5.31$ for $w_0w_a$CDM on DES-Dovekie), consistent with standard DESI DR2 model-selection diagnostics~\cite{DESI:2025zgx}.

    \item \emph{Physical phantom crossing without unphysical high-$z$ divergence:} As shown in Fig.~\ref{fig:wz_bao}(a) and Fig.~\ref{fig:posteriors}(c), the \texttt{KGB-min} posterior resides cleanly inside the phantom-crossing quadrant: $w_0 = -0.843 \pm 0.048$, $w(0.5) = -1.033 \pm 0.037$, and $w(1.0) = -1.100 \pm 0.078$ (DES-Dovekie), crossing $w = -1$ near $z_{\rm cross} \approx 0.35$. Unlike linear CPL ($w_0 + w_a z/(1+z)$), which grows increasingly phantom at high redshift, the braided scalar smoothly reaches a bounded minimum $w_{\min} \approx -1.14$ at $z \approx 1.0$ and relaxes back toward $-1$ as the field returns to the MD braiding attractor. Furthermore, because $V(\phi) > 0$ remains strictly positive along the exponential tail, our braided mechanism achieves this bounded phantom crossing without invoking negative-energy (Anti-de Sitter) vacua~\cite{Gialamas:2025pwv}, while remaining observationally distinguishable from canonical quintessence via its late-time gravitational enhancement $\mu_{\rm QS} > 1$.

    \item \emph{Data preference for the Global No-Ghost regime:} Allowing $\mu$ to vary in \texttt{KGB-gen} yields $\mu = 0.46 \pm 0.28$ (Pantheon+) and $\mu = 0.53 \pm 0.31$ (DES-Dovekie), naturally sitting well inside our analytical Global No-Ghost bound $\mu < \sqrt{3/2} \approx 1.225$ without hitting the upper prior boundary, while providing only a marginal $\Delta\chi^2 \approx -0.26$ improvement over fixed $\mu = 1$ on DES-Dovekie.

    \item \emph{Automatic Solar System screening across the entire posterior:} Figure~\ref{fig:posteriors}(d) demonstrates that \emph{every single posterior sample} favored by DESI DR2 automatically produces $\rV \gtrsim 160\,\mathrm{pc} \gg r_{\rm Solar}$ ($\rV = 241^{+82}_{-43}\,\mathrm{pc}$ for DES-Dovekie; $285^{+293}_{-72}\,\mathrm{pc}$ for Pantheon+), suppressing local fifth forces at Saturn to $\Delta\Phi'/\Phi_N' \approx (7\text{--}9) \times 10^{-11}$.
\end{enumerate}

\section{Discussion and Conclusions}
\label{sec:conclusions}

We have constructed and observationally tested a unified luminal Horndeski framework---\emph{Braided Quintessential Inflation}---that connects primordial inflation, post-inflationary kination, late-time DESI DR2 phantom crossing, and Solar System Vainshtein screening within a single scalar field $\phi$ minimally coupled to the Ricci scalar ($G_4 = \Mpl^2/2$).

Our analysis resolves three distinct theoretical and observational bottlenecks highlighted by 2025--2026 cosmological data:
\begin{itemize}
    \item \emph{ACT DR6 + Primordial GW consistency:} By replacing the standard exponential $\tanh$ $\alpha$-attractor with the $C^\infty$ algebraic-sigmoid ($p=3$ pole) potential~\eqref{eq:V_alg}, the inflationary spectral tilt shifts from $1 - 2/N_*$ to $1 - 3/(2N_*)$, placing $n_s \in [0.971, 0.975]$ squarely inside the $1\sigma$ ACT DR6 \texttt{P-ACT-LB} contour while allowing high reheating temperatures $\Treh \in [10^7, 10^{13}]\,\mathrm{GeV}$ that keep kination-enhanced primordial gravitational waves well below $\dNeff < 0.17$.
    \item \emph{Ghost-free DESI DR2 phantom crossing:} Having shown that canonical thawing KGB ($k=1$) hits a gradient-instability wall before crossing $w=-1$, we demonstrated that a smooth kinetic transition $k(\phi): +1 \to -1$ stabilized by braiding $g(\phi)X\Box\phi$ (obeying the global no-ghost bound $g'/g < \sqrt{3/2}\,\Mpl^{-1}$) locks onto an exact RD/MD tracking attractor ($\Gs = 5 \to 3$, $\Fs = 7 \to 11/3$, $\Omega_\phi \propto (H_0/H)^4 \ll 1$) before waking up at $z \lesssim 2$ to produce a healthy phantom crossing. Against Planck 2018 CMB priors, DESI DR2 BAO, and DES-Dovekie supernovae, the minimal five-parameter model \texttt{KGB-min} improves over $\Lambda$CDM by $\Delta\chi^2 = -8.64$ ($\Delta\mathrm{AIC} = -4.64$), with $\Delta\chi^2 = -5.19$ ($\Delta\mathrm{AIC} = -1.19$) for Pantheon+.
    \item \emph{Exact Solar System screening without $\dot{G}_N/G_N$ drift:} We proved that the static spherically symmetric Vainshtein equation~\eqref{eq:vainshtein_quad} has a strictly positive discriminant $\Delta = \Fs^2 + 16\bar{X}g^2 y_N > 0$ globally, guaranteeing branch-cut-free screening with $\rV \approx 214\text{--}285\,\mathrm{pc}$, $\Delta\Phi'/\Phi_N'(10\,\mathrm{AU}) \sim 10^{-10}$, identically zero local $\dot{G}_N/G_N = 0$, and constant Type Ia supernova Chandrasekhar masses.
\end{itemize}

Two subtle theoretical and observational aspects merit future study. First, along the MD braiding attractor and around $z \sim 1$, the scalar sound speed mildly exceeds unity ($c_s^2 \approx 1.25\text{--}1.30$) before dropping to $c_s^2 \approx 0.45\text{--}0.55$ at $z = 0$; as established for shift-symmetric and braided k-essence/Galileon theories~\cite{Babichev:2007dw}, mild superluminality around a Lorentz-breaking cosmological background does not imply causal paradoxes or closed timelike curves, though UV-completion positivity bounds remain an active frontier. Second, while our analysis focused on exact background distances, stability, and quasi-static screening, the model makes sharp, falsifiable predictions for upcoming surveys: (i) primordial tensor modes $r_{0.05} \sim 5\times 10^{-4}\text{--}0.025$ accessible to LiteBIRD and Simons Observatory/CMB-S4; and (ii) a $\sim 15\text{--}30\%$ enhancement of the linear-scale gravitational coupling $\mu_{\rm QS}(0) = 1.24 \pm 0.15$ (with zero gravitational slip $\eta = \Phi/\Psi = 1$) at $z \lesssim 0.8$, which will be decisively tested by full-shape redshift-space distortion and weak-lensing measurements from DESI and Euclid using Boltzmann implementations such as \texttt{hi\_class}~\cite{Bellini:2014fua,Cataneo:2025kgb}.

\begin{acknowledgments}
Symbolic derivations were verified using \texttt{SymPy}, numerical integrations with \texttt{SciPy}, and cosmological likelihoods evaluated using public data releases from DESI DR2, Pantheon+, and DES-SN5YR Dovekie.
\end{acknowledgments}

\appendix

\section{Numerical Implementation and Code Availability}
\label{app:code}

To ensure full reproducibility of all analytical derivations, numerical tables, MCMC chains, and figures presented in this work, the complete Python analysis pipeline is publicly archived on GitHub at
\begin{center}
\url{https://github.com/sergiokapone/braided-quintessential-inflation}
\end{center}
The repository is organized into four self-contained modules:
\begin{itemize}
    \item \texttt{code/stage1\_symbolic\_and\_screening.py} and \texttt{code/stage1\_kgb\_verify\_and\_scan.py}: \texttt{SymPy} verification of the exact FLRW equations~\eqref{eq:F1}--\eqref{eq:eom}, Bianchi identity, perturbation stability coefficients~\eqref{eq:Gs}--\eqref{eq:Fs}, and the quasi-static identity $c_\phi - 2\bar{X}^2 g^2/\Mpl^2 \equiv \Fs$ underlying Eq.~\eqref{eq:vainshtein_quad}.
    \item \texttt{code/stage2\_early\_universe.py}: Exact numerical inflationary ODE integrator for Models~I and~II, self-consistent $N_*$ matching~\eqref{eq:Nstar}, and kination GW bound~\eqref{eq:dNeff} reproducing Table~\ref{tab:inflation} and Fig.~\ref{fig:inflation}.
    \item \texttt{code/stage3\_likelihoods\_check.py} and \texttt{code/stage3\_mcmc\_fit.py}: Cosmological background likelihoods (Planck 2018 compressed priors, DESI DR2 BAO, Pantheon+, and DES-Dovekie), fourth-order Runge--Kutta KGB background solver with secant shooting and stability priors, and affine-invariant Goodman--Weare ensemble MCMC sampler reproducing Tables~\ref{tab:model_comp}--\ref{tab:posteriors}.
    \item \texttt{code/stage4\_make\_figures.py}: Script generating all publication figures (Figs.~\ref{fig:transition}--\ref{fig:posteriors}) directly from the saved numerical outputs and MCMC chains.
\end{itemize}
All observational data files are fetched directly from the official public repositories of DESI (\texttt{CobayaSampler/bao\_data}), Pantheon+ (\texttt{PantheonPlusSH0ES/DataRelease}), and DES-SN5YR Dovekie (\texttt{des-science/DES-SN5YR}).

\bibliographystyle{apsrev4-2}
\bibliography{references}

\end{document}